\documentclass[lettersize,journal]{IEEEtran}
\usepackage{amsmath,amsfonts}
\usepackage{array}
\usepackage{subcaption}
\usepackage{textcomp}
\usepackage{stfloats}
\usepackage{url}
\usepackage{verbatim}
\usepackage{graphicx}
\usepackage{cite}
\usepackage{amsmath} 
\usepackage{amssymb}  
\usepackage{threeparttable}
\usepackage{xcolor}
\usepackage{fancyhdr}
\usepackage{float}
\usepackage{colortbl}
\usepackage{dcolumn}
\usepackage{siunitx}
\usepackage{diagbox}
\usepackage{graphicx}
\usepackage{hyperref}
\usepackage{amsthm} 
\usepackage{cite}
\usepackage[dvipsnames]{xcolor}
\usepackage{threeparttable}
\usepackage{csquotes}
\usepackage{arydshln}

\theoremstyle{definition} 
\newtheorem{myTheo}{Theorem}
\newtheorem{myDef}{Definition}
\newtheorem{myLem}{Lemma}
\newtheorem{myRem}{Remark}
\newtheorem{myAss}{Assumption}
\newtheorem{myCor}{Corollary}

\usepackage[linesnumbered,ruled]{algorithm2e}
\usepackage{booktabs}

\usepackage[T1]{fontenc}

\begin{document}

\title{Gaussian Process-based Robust Model Predictive Control with Uncertainty-aware Safe Exploration}

\author{Yifei~Li$^{*}$ 
\thanks{$^{*}$Corresponding author.}%
\thanks{Yifei Li is with the Section Control and Simulation, Faculty of Aerospace Engineering, Delft University of Technology, Kluyverweg 1, 2629 HS, Delft, the Netherlands (e-mail: y.li-34@tudelft.nl).}}%



\maketitle

\begin{abstract}
Gaussian process (GP) regression has shown it effectiveness in learning uncertainties of the dynamical system. Its combination with Model Predictive Control (MPC) achieves constrained optimal control under model probabilistic uncertainty. This paper develops epistemic uncertainty-aware safe exploration in GP-MPC framework to achieve constraint satisfactions. We use information-gain-ratio in the objective function design that balances between exploration and exploitation.
\end{abstract}

\vspace{0.5em}


\section{Introduction}

\IEEEPARstart{M}{odel} Predictive Control (MPC) is an effective method to solve Optimal Control Problem (OCP) under constraints. Solving MPC relies on multi-step state predictions using a well-calibrated system model to ensure constraint satisfaction and recursive feasibility. As such, the control performance degrades as the model error increases, leading to the development of robust model predictive control, such as tube-MPC and adaptive tube-MPC. Despite of these successes, the uncertainty is treated in a deterministic way. An unresolved issue is how to characterize and incorporate probabilistic uncertainty. 

MPC uses approximated models, such as DNNs and GPs in the case of imperfect knowledge of dynamics. In offline stage, a dataset is used to train the approximated model. In online stage, the model can adapt according to samples. An overview is seen in \cite{LukasARC2020}. In \cite{ZanonTAC202166}, the unknown nonlinearity is approximated by a DNN.
However, it does not provide uncertainty estimate. In contrast, GP models provide uncertainty estimates,  and achieves uncertainty-aware decision-making in control design.

Gaussian Processes (GP) regression enables learning a probabilistic system model in a supervised learning way \cite{Rasmussen2006Gaussian}. GP models can capture two kinds of uncertainties: (1) epistemic uncertainty, that arises from limited samples, which provide limited knowledge of the system dynamics; (2) aleatoric uncertainty, which comes from the inherent stochasticity in the system dynamics or measurement noise. In \cite{PrajapatAutomatica2026}, GP has been integrated into MPC with finite-sample guarantees. An overview is seen in \cite{ScampicchioARC2025}. For RL, epistemic uncertainty is considered in epistemic bellman operator \cite{VanDerVaartAAAI25}, and approximate value function \cite{Rasmussen2003Gaussian}. Compared to DNN for point-estimates, GP models enable probabilistic description of unknown dynamics or value function, providing more complete information. Potentially, it achieves uncertainty-aware control. 


The performance guarantee for data-drive MPC, LQR, ADP is based on sufficiently diverse samples in grids of the state space \cite{Berkenkamp2017NIPS} and their performance, such as constraint satisfaction and stability may degrade when limited samples or sparse samples are available. Sparse sample distribution increases the model uncertainty and challenges the robustness of the controllers \cite{ScampicchioARC2025}. In this case, online learning is helpful to improve the control performance and reduce uncertainty through modifying the learned model online. This brings a new problem: uncertainty-aware exploration. For example, an action can be selected to increase or decrease uncertainty of the GP model or value function, namely aggressive or conservative exploration. As a result, the states are driven to more uncertain regions for exploration, or to more deterministic regions to encourage safety \cite{Homola2025AIAA}.

Safe exploration aims to search for informative samples for online-learning control. A safe exploration policy can be designed using robust MPC to ensure both feasibility and stability \cite{ZanonTAC202166}. In \cite{ZanonTAC202166}, a DNN is used to approximate unknown nonlinearity, which lacks of consideration of probabilistic uncertainty. In GP theory \cite{Koller2019,LedererNIPS2026}, the mutual information gain is commonly used to measure uncertainty decrease. This measure potentially assists to design an uncertainty-aware control that tries to maximizes information-gain. Considering in an optimal control, such as GP-MPC, using mutual information gain brings a trade-off between maximizing the information-gain-performance-loss ratio and constraint satisfaction, which is also known as the dual control problem \cite{AkselIFAC201369,AlpcanTNNL2015}. The state-of-the-art research brings up a research question:

\textbf{How to balance between maximizing information gain while ensuring constraint satisfaction during exploration?}

Traditional adaptive control deals with such cases but does not take the epistemic uncertainty into account. Meantime, the previous GP-based methods, such as GP-MPC, GP-Control Lyapunov Function (CLF) also do not use active learning (exploration) based on the probability of prediction.

Robust control policies can be learned by minimizing the adverse-tail outcomes of a distributional value function that accounts for model uncertainty, instead of its expectation. This has been studied via Conditioning Value at Risk (CVaR), that describes the tail-outcomes of the distribution in distributional and constrained soft actor critic \cite{YangAAAI2021} and stochastic MPC in \cite{TooranjipourIEEE202403}.



The main contributions are summarized as follows.

\begin{itemize}
    \item We develop uncertainty-aware safe exploration in a robust MPC framework that ensures feasibility of actions and stability is developed for constrained optimal control.
    \item We bound the risk that the estimated worst-case uncertainty is insufficiently conservative.
    \item Epistemic uncertainty-aware exploration is developed while ensuring state and action constraints.
\end{itemize}

The remainder of this paper is organized as follows. Section \ref{section_preliminaries} introduces the Gaussian process regression for nonlinear system identification. Section \ref{uncertainty_set} introduces the uncertainty set of GP model. Section \ref{GP_MPC} formulates the GP-MPC framework for constrained optimal control. Section \ref{MPC_forward_analysis} derives the forward N step propagation using GP model. Section \ref{section_simulation} presents simulation results on a pendulum. Section \ref{section_conclusion} concludes this paper.

\section{Preliminaries}\label{section_preliminaries}

\subsection{Dynamics model with uncertainties}
Consider a discrete-time nonlinear dynamical system:

\begin{equation}\label{nonlinear_system}
\begin{aligned}
    x_{k+1}=f(x_{k},u_{k})& = Ax_{k}+Bu_{k}+g(x_{k},u_{k})\\
    y_{k}&=x_{k}+\varepsilon_{k} 
\end{aligned}
\end{equation}\\
where $x_{k}\in\mathbb{R}^{m}$ is the state vector and $u_{k}\in\mathbb{R}^{n}$ is the control input vector at discrete-time index $k\in\mathbb{N}$. $y_{k}$ is the state measurement disturbed by a random noise $\varepsilon\sim\mathcal{N}(0,\lambda^{2})$. We assume the noise is zero mean and independent and identically distributed (i.i.d). The full system dynamics are denoted by $f:\mathbb{R}^{m\times n}\rightarrow\mathbb{R}^{n}$. We assume the known linear dynamics are $(A,B)$, and the unknown state- and action-dependent dynamics $g^{*}:\mathbb{R}^{m}\times\mathbb{R}^{n}\rightarrow\mathbb{R}^{n}$, which will be modeled using an offline dataset.


\begin{myAss}\label{assumption_deterministic}
    The true system dynamics are deterministic.
\end{myAss}

\begin{myRem}
    Assumption \eqref{assumption_deterministic} can be true even we establish a probabilistic system model due to the uncertainty of noise and limited samples. This case is also considered in \cite{PrajapatAutomatica2026} and some paper consider only epistemic uncertainty \cite{PrajapatCDC2024}.
\end{myRem}

\begin{myRem}
    Using a linear model $(A,B)$ in optimal control leads to a linear programming (LP) problem, which is computational efficient than nonlinear programming (NLP).
\end{myRem}

\subsection{Approximate nonlinearity}
We use a GP model to approximate $g(\cdot)$ with both mean and variance estimates, which is also seen as a nonlinear system identification problem. The basic principle of GP regression in a supervised learning way is give as follows.

\begin{myLem}[GP regression]
Define a state-input vector as $z_k = [x_k^\top,\;u_k^\top]^\top \in \mathbb{R}^{n+m}$, which is used to be the input of a GP model. This definition is for the dependence of $g(\cdot)$ on both state $x$ and control $u$. The residual observation is defined as $y_k = x_{k+1}-Ax_k-Bu_{k}$. The GP model is defined as
$\hat{g}(\cdot)\sim\mathcal{GP}\left(m_{0}(\cdot),k(\cdot,\cdot)\right)$, where $m_{0}(\cdot)\in\mathbb{R}^{n\times 1}$ is the mean, $k(\cdot,\cdot)\in\mathbb{R}^{n\times 1}$ is a positive-semidefinite covariance kernel function. A commonly used kernel is squared exponential (SE) kernel:
\begin{equation}\label{eq:gp_gaussian_kernel}
    k(z,z')=
    \sigma_{f}^2
    \exp\left(
    -\frac{\Vert z-z'\Vert^{2}}{2\ell^{2}}
    \right)
\end{equation}\\
where $\sigma_{f}^{2}$ is the signal variance, and $\ell$ is the characteristic length scale. Equation \eqref{eq:gp_gaussian_kernel} indicates the SE kernel
describes the similarity between the input vector $z$ and a training sample $z^{\prime}$, and gives a covariance structure of the estimate.    
\end{myLem}

For training dataset, we define $\mathcal D_N=\left\{(z_i,y_i)\right\}_{i=1}^{N}$ as a set of offline-collected state measurements, and the posterior distribution of each GP at a query point $z$ is $\hat{g}(z)\mid\mathcal D_N\sim \mathcal N\left(\mu_{N}(z),\sigma_{N}^2(z) \right)$. Using a zero prior mean $m_{0}(\cdot)=0$, the posterior mean and variance are 
\begin{align}
    \mu_{N}(z)
    &=
    \mathbf k_{N}^{\top}(z)
    A^{-1}_{N}\mathbf y,
    \label{eq:gp_mean}\\
    \sigma_{N}^2(z)
    &=
    k(z,z)-
    \mathbf k_{N}^{\top}(z)
    K_{N}^{-1}
    \mathbf k_{N}(z),
    \label{eq:gp_variance}
\end{align}
where $A_{N}=K_{N}+\sigma^{2}_{n}\textbf{I}$ is the covariance matrix constructd by data, $\mathbf k_{N}(z)=
[k(z_1,z),\ldots,k(z_N,z)]^\top$ is the covariance vector between, and the Gram matrix $\textbf{K}_{N}\in\mathbb R^{N\times N}$ is the kernel matrix with entries
$[K_{N}]_{ij}=k(z_i,z_j)$, the
covariance matrix between pairs of input points in
and $\mathbf y=[y_{1},\ldots,y_{N}]^\top$ is the measurement vector.

\begin{myRem}
    Epistemic and aleatoric uncertainty are separately considered in the GP model \cite{PrajapatAutomatica2026}. Epistemic uncertainty can be reduced by updating model using additional informative samples, whereas aleatoric uncertainty is inherent to the system dynamics and cannot be eliminated through control design or additional data.
\end{myRem}

\begin{myRem}
    The kernel typically depends on so called hyperparameters $\kappa$ which allow to shape the prior distribution without changing properties of the sample functions such as periodicity or stationarity. Although there is a variety of methods available for hyperparameter tuning, in control-oriented applications they are often fitted to the training data by maximizing the marginal (see again Williams and Rasmussen (1996)) using conjugate gradients.
\end{myRem}

\begin{myDef}[Reproducing Kernel Hilbert Space (RKHS)\cite{HoischenEAAI2026}]

An RKHS is a function space in which the kernel defines an inner product and a norm. For a positive-definite kernel $k$, the reproducing property gives $g^*(z)=\langle g^*,k(z,\cdot)\rangle_{\mathcal H_k}$. The RKHS norm is $\|g^*\|_{\mathcal H_k}=\sqrt{\langle g^*,g^*\rangle_{\mathcal H_k}}$, which measures the complexity of a function relative to the chosen kernel. For example, consider the squared-exponential (SE) kernel \eqref{eq:gp_gaussian_kernel}. Its RKHS favors functions that are smooth at a scale determined by the length-scale \(l\). A small RKHS norm generally corresponds to a function that is less complex relative to this kernel. Importantly, the RKHS norm is not simply the maximum function magnitude or its derivative. It depends on the entire function and the selected kernel.

\begin{myAss}[Bounded norm]\label{Ass_Bounded-norm}
    By the reproducing property and Cauchy–Schwarz inequality,
\begin{equation}
    \begin{aligned}
|g^*(z)|
&=
|\langle g^*,k(z,\cdot)\rangle_{\mathcal H_k}|\\
&\leq
\|g^*\|_{\mathcal H_k}
\|k(z,\cdot)\|_{\mathcal H_k}\\
&=
\|g^*\|_{\mathcal H_k}\sqrt{k(z,z)}.
\end{aligned}
\end{equation}

Therefore, $|g^*(z)|\leq B_{g}\sqrt{k(z,z)}$.

For the RBF kernel, one has $k(z,z)=\sigma^{2}$, so $|g^*(z)|\leq B_{g}\sigma_{f}$. Thus, a bounded RKHS norm also implies a bounded function magnitude when the kernel diagonal is bounded. However, the more important implication is that the function belongs to a restricted class of functions with controlled complexity. Assumption \eqref{Ass_Bounded-norm} does not only assume that the unknown function is bounded, it imposes a form of functional regularity and complexity constraint on the unknown dynamics.
\end{myAss}

Under Assumption \eqref{Ass_Bounded-norm}, suppose the GP posterior mean is \(\mu_N(z)\), and define the approximation error as $e_N(z)=g^*(z)-\mu_N(z)$. Under suitable assumptions on the kernel, observation noise, and sampling process, the bounded RKHS norm allows us to establish a high-probability error bound of the form
$|g^*(z)-\mu_N(z)|\leq\sqrt{\beta_N(\delta)}\,\sigma_N(z)$ with probability at least \(1-\delta\), where:
\(\beta_N(\delta)\) depends on the RKHS norm bound, confidence level, and information gain;
\(\sigma_N(z)\) is the GP posterior standard deviation;
\(N\) is the number of training observations.
This is particularly useful for robust MPC because it allows us to construct a state-dependent uncertainty set:
\[
g^*(z)\in
\left[
\mu_N(z)-\sqrt{\beta_N}\sigma_N(z),
\;
\mu_N(z)+\sqrt{\beta_N}\sigma_N(z)
\right].
\]

The resulting set can be incorporated into robust constraint propagation. Physically, the assumption means that the unknown component \(g^*(x,u)\) has a certain degree of regularity and can be represented within the function space induced by the selected kernel. It does not mean (1) The unknown dynamics are exactly Gaussian. (2) The unknown dynamics are generated by a Gaussian process. (3) The approximation error is zero.
- The model is necessarily linear or globally smooth in every possible sense. Rather, it is a mathematical regularity assumption that enables finite-data generalization analysis.

\begin{myRem}
    There is an important distinction between assuming
$g^*\in\mathcal H_k$, and assuming $
\|g^*\|_{\mathcal H_k}\leq B_g$. The first states that the unknown function belongs to the RKHS. The second additionally imposes a quantitative complexity bound, which is what is needed in standard GP confidence-bound results. Also, the choice of kernel matters: the same function can have a small norm under one kernel and a large norm under another. Therefore, the assumption should be interpreted relative to the selected kernel and its hyperparameters.
\end{myRem}

In \cite{Lederer2019NIPS}, a new bound of the posterior variance is derived and given as

\begin{myLem}[Posterior Variance Bound \cite{Lederer2019NIPS}]
    Consider a GP with Lipschitz continuous kernel $k(\cdot,\cdot)$ with Lipschitz constant $L_{k}$, and input training data set $\mathbb{D}^{x}_{N}=\left\{x^{(i)}\right\}^{N}_{i}$ and observation noise variance $\sigma^{2}$. Let $\mathbb{B}_{\rho}(\textbf{x}^{*}):\left\{x^{\prime}\in\mathbb{D}^{x}_{N}:\Vert x^{\prime}-x^{*}\leq \rho\Vert\right\}$ denote the training data set restricted to a ball aroound $x^{*}\in\mathbb{X}$ with radius $\rho$. Then, for each $x\in\mathbb{X}$, $x^{*}\in\mathbb{X}$ and $\rho\leq k(x,x)/L_{k}$, the posterior variance is bounded by
    \begin{equation}
\begin{aligned}
\sigma_N^2(x) \leq
\frac{
\left(
2L_k\rho\big(k(x,x)+k(x^*,x)\big)
-L_k^2\rho^2
\right)
|B_\rho(x^*)|
+\sigma_n^2 k(x,x)
}{
|B_\rho(x^*)|
\left(k(x^*,x^*)+2L_k\rho\right)
+\sigma_n^2
}.
\end{aligned}
\end{equation}
\end{myLem}

\subsection{Lipschitz continuity}

It is already known that the SE kernel \eqref{eq:gp_gaussian_kernel} is inherently Lipschitz continuous:

\begin{myDef}[Lipschitz continuity]
    The SE kernel \eqref{eq:gp_gaussian_kernel} is Lipschitz continuous as $\Vert k(z_{1},z^{\prime})-k(z_{2},z^{\prime})\Vert\leq L_{k}\Vert z_{1}-z_{2}\Vert$
\end{myDef}

Let \(\mathcal X\) be a nonempty input space and \(k:\mathcal X\times\mathcal X\rightarrow\mathbb R\) be a symmetric positive-definite kernel. According to the Moore–Aronszajn theorem, there exists a unique Hilbert space of functions \(\mathcal H_k\), referred to as the reproducing kernel Hilbert space (RKHS) associated with \(k\), such that \(k(x,\cdot)\in\mathcal H_k\) for every \(x\in\mathcal X\), and the following reproducing property holds:
\[
g^{*}(x)=\langle g^{*},k(x,\cdot)\rangle_{\mathcal H_k},
\qquad \forall g^{*}\in\mathcal H_k,\;x\in\mathcal X.
\]
Furthermore, the linear span of the kernel functions is dense in \(\mathcal H_k\), i.e.,
\[
\mathcal H_k=
\operatorname{span}
\{k(x,\cdot):x\in\mathcal X\},
\]
where the closure is taken with respect to the RKHS norm. Consequently, functions in \(\mathcal H_k\) can be represented or approximated by linear combinations of kernel functions, while the associated inner product and norm provide a measure of function similarity and complexity, respectively.
\end{myDef}

\begin{myLem}[GP approximation error bound]
Given a set of noiseless observations
$\mathcal D_N=\{(z_i,g(z_i))\}_{i=1}^{N}$,
let $\mu_N(z)$ and $\sigma_N(z)$ denote the posterior mean
and standard deviation of the GP, respectively.
Then, the approximation error satisfies
\begin{equation}
    |g(z)-\mu_N(z)|
    \leq B_g\sigma_N(z),
    \quad \forall z\in\mathcal Z.
\end{equation}\\
where $N$ denotes the number of available training samples, and $\sigma_N(z)$ represents the posterior standard deviation of the GP at the query point $z$ after conditioning on these $N$ samples, characterizing the epistemic uncertainty associated with limited data.
\end{myLem}

\begin{myLem}[Finite-sample GP approximation error]
\label{lem:gp_error}
Consider a nonlinear system \eqref{nonlinear_system}, where $g^{*}:\mathcal{Z}\rightarrow\mathbb{R}^{n_d}$ is an unknown function and
$\mathcal{Z}\subset\mathbb{R}^{n_x+n_u}$ is a compact domain.
Let $z(k)=\begin{bmatrix}
        x^\top(k) & u^\top(k)
    \end{bmatrix}^{\top}$. Suppose that $N$ training samples $\mathcal{D}_N=\left\{
        \bigl(z_i,y_i\bigr)\right\}_{i=1}^{N}$ are available, where $y_i = g^{*}(z_i)+\nu_i$, and $\nu_i$ is a zero-mean $R$-sub-Gaussian observation noise. A Gaussian process prior is imposed on $g^{*}$ with kernel $k_{\vartheta}(\cdot,\cdot)$ and hyperparameters $\vartheta$. The hyperparameters are estimated from the training data by maximizing the log marginal likelihood
\begin{equation}
\begin{aligned}
    \hat{\vartheta}
    =
    \arg\max_{\vartheta}\;
    &
    -\frac{1}{2}Y_N^\top
    \left(K_N(\vartheta)+\sigma_\nu^2 I\right)^{-1}Y_N
    \\
    &-\frac{1}{2}
    \log
    \left|
        K_N(\vartheta)+\sigma_\nu^2 I
    \right|
    -\frac{N}{2}\log(2\pi),
\end{aligned}
\end{equation}
where $Y_N=    \begin{bmatrix}
        y_1 & \cdots & y_N
    \end{bmatrix}^{\top}$ and $
    K_N(\vartheta)=\left[
        k_{\vartheta}(z_i,z_j)
    \right]_{i,j=1}^{N}$. For a query point $z\in\mathcal{Z}$, let $\mu_N(z)$ and $\Sigma_N(z)$ be the corresponding GP posterior mean and covariance, respectively. Assume that $g^{*}$ belongs to the RKHS $\mathcal{H}_{k_{\hat{\vartheta}}}$ associated with the learned kernel and satisfies $\left\|g^{*}\right\|_{\mathcal{H}_{k_{\hat{\vartheta}}}}\leq B_g$. Then, for any $\delta\in(0,1)$, there exists a confidence parameter
$\beta_N(\delta)>0$ such that, with probability at least $1-\delta$,
\begin{equation}
    \left\|
        g^{*}(z)-\mu_N(z)
    \right\|
    \leq
    \sqrt{\beta_N(\delta)}
    \left\|
        \Sigma_N^{1/2}(z)
    \right\|,
    \qquad
    \forall z\in\mathcal{Z}.
    \label{eq:gp_confidence_bound}
\end{equation}
Consequently, defining the GP approximation error as
\begin{equation}
    e_N(z)
    :=
    g^{*}(z)-\mu_N(z),
\end{equation}
one has
\begin{equation}
    \left\|
        B_d e_N(z)
    \right\|
    \leq
    \left\|B_d\right\|
    \sqrt{\beta_N(\delta)}
    \left\|
        \Sigma_N^{1/2}(z)
    \right\|,
    \qquad
    \forall z\in\mathcal{Z}.
    \label{eq:gp_dynamics_error_bound}
\end{equation}
\end{myLem}

Using the GP posterior mean as an approximation of the unknown function, define the nominal GP-based dynamics as
\begin{equation}
    \hat{f}_N(x,u)
    =
    f(x,u)+B_d\mu_N(x,u).
\end{equation}
Then, the actual system can be expressed as
\begin{equation}
    x(k+1)
    =
    \hat{f}_N(x(k),u(k))
    +
    B_d
    \left(
        e_N(z(k))+w(k)
    \right),
    \label{eq:gp_augmented_dynamics}
\end{equation}
where $e_N(z)$ represents the GP model approximation error.
According to Lemma~\ref{lem:gp_error}, this error is bounded with probability
at least $1-\delta$ by
\begin{equation}
    \left\|
        B_d e_N(z)
    \right\|
    \leq
    \underbrace{
        \left\|B_d\right\|
        \sqrt{\beta_N(\delta)}
        \left\|
            \Sigma_N^{1/2}(z)
        \right\|
    }_{\triangleq\,\varepsilon_N(z)}.
    \label{eq:gp_error_bound}
\end{equation}

\begin{myAss}[Lipschitz continuity of $f(\cdot)$]
The origin is a steady state for system \eqref{section_preliminaries}, and \(g^*(\cdot)\) is locally Lipschitz continuous in \(x\) over the domain \(\mathcal{X}\times\mathcal{U}\), i.e., there exists a constant \(0\leq L_{g^*}<\infty\) such that, for all \(x_1,x_2\in\mathcal{X}\) and all \(u\in\mathcal{U}\),
\begin{equation}
    \|g^*(x_1,u)-g^*(x_2,u)\|
    \leq L_{g^*}\|x_1-x_2\|.
\end{equation}
\end{myAss}

\begin{myTheo}[GP approximation-error bound]
Let \(g^*:\mathcal{Z}\rightarrow\mathbb{R}\) be an unknown Lipschitz continuous function with constant \(0\leq L_{g^*}<\infty\). Denote a dataset by $
\mathcal{D}_N=\{(z_i,g^*(z_i))\}_{i=1}^{N}$,
whose GP posterior mean interpolates the training observations, i.e.,
$\mu_N(z_i)=g^*(z_i),\quad \forall i=1,\ldots,N$. Then, the approximation error of GP regression on \(\mathcal{D}_N\) satisfies
\begin{equation}
    |g^*(z)-\mu_N(z)|
    \leq L_{g^*}d_N(z),
\end{equation}
where $d_N(z)=\min_{i=1,\ldots,N}\|z-z_i\|$.
\end{myTheo}

\begin{proof}
For any \(z\in\mathcal{Z}\), let
$i^*=\arg\min_{i\in\{1,\ldots,N\}}\|z-z_i\|$. By the Lipschitz continuity of \(g^*(\cdot)\),$|g^*(z)-g^*(z_{i^*})|
    \leq L_{g^*}\|z-z_{i^*}\|
    =L_{g^*}d_N(z)$. Since the GP interpolates the training observations, $\mu_N(z_{i^*})=g^*(z_{i^*})$.Thus,
\begin{equation}
    |g^*(z)-\mu_N(z_{i^*})|
    \leq L_{g^*}d_N(z).
\end{equation}
\end{proof}

\begin{myRem}
The proof above establishes an upper bound on the difference between \(g^*(z)\) and the GP prediction at the nearest training point, \(\mu_N(z_{i^*})\), rather than the GP posterior mean at the query point, \(\mu_N(z)\). Therefore, the stated theorem does not follow from Lipschitz continuity of \(g^*\) alone.

To obtain a bound for the actual GP prediction, we make an additional assumption of Lipschitz continuity of the posterior mean with constant \(L_{\mu_N}\). In this case,
\[
|g^*(z)-\mu_N(z)|
\leq (L_{g^*}+L_{\mu_N})d_N(z).
\]
This follows by inserting the nearest training point and applying the triangle inequality.
\end{myRem}

\begin{myCor}[Lipschitz-based GP prediction error bound]
Under the assumptions that \(g^*\) and \(\mu_N\) are Lipschitz continuous with constants \(L_{g^*}\) and \(L_{\mu_N}\), respectively, and that \(\mu_N(z_i)=g^*(z_i)\) for all training samples, the prediction error satisfies
\begin{equation}
    |g^*(z)-\mu_N(z)|
    \leq
    (L_{g^*}+L_{\mu_N})d_N(z),
    \quad \forall z\in\mathcal{Z}.
\end{equation}
\end{myCor}

\begin{myRem}
This gives a deterministic approximation-error bound based on sample coverage. It is distinct from the RKHS-based GP bound \(B_{g^*}\sigma_N(z)\), which uses the kernel-induced function-space structure rather than Lipschitz constants.
\end{myRem}

\section{Uncertainty set}\label{uncertainty_set}

\begin{myDef}[Ellipsoidal uncertainty set]
Consider the system \eqref{nonlinear_system}, and a prescribed confidence level $1-\delta\in(0,1)$, the ellipsoidal GP model uncertainty set is defined as
\begin{equation}
    \mathcal E_N^{1-\delta}(z)
    :=
    \left\{
    g\in\mathbb{R}^{n_d}:
    \left(g-\mu_N(z)\right)^\top
    \Sigma_N(z)^{-1}
    \left(g-\mu_N(z)\right)
    \leq
    \chi^2_{n_d,1-\delta}
    \right\},
\end{equation}
where $\chi^2_{n_d,1-\delta}$ denotes the
$(1-\delta)$-quantile of the $\chi$-square distribution with
$n_d$ degrees of freedom.
\end{myDef}

\begin{myLem}[Probabilistic containment of the model uncertainty]
Under the Gaussian posterior assumption, the ellipsoidal uncertainty set $\mathcal E_N^{1-\delta}(z)$ satisfies
\begin{equation}
    \Pr\left(
        g^*(z)\in
        \mathcal E_N^{1-\delta}(z)
        \,\middle|\,
        \mathcal D_N
    \right)
    =
    1-\delta.
\end{equation}
\end{myLem}

\section{GP-MPC formulation}\label{GP_MPC}

\subsection{GP-MPC formulation}

Considering the GP residual model in an MPC formulation:

\begin{equation}
\begin{aligned}
\min_{\{u_{k|t}\}_{k=0}^{N-1}} \quad
& \sum_{k=0}^{N-1}
\ell(x_{k|t},u_{k|t})
+V_f(x_{N|t})\\
\text{s.t.}\quad
& x_{0|t}=x_t,\\
& x_{k+1|t}
=Ax_{k|t}+Bu_{k|t}+\mathrm{GP}(z_{k|t}),\\
& z_{k|t}=
\begin{bmatrix}
x_{k|t}^{\top} & u_{k|t}^{\top}
\end{bmatrix}^{\top},\\
& x_{k|t}\in\mathcal{X},
\quad k=0,\ldots,N,\\
& u_{k|t}\in\mathcal{U},
\quad k=0,\ldots,N-1,\\
& x_{N|t}\in\mathcal{X}_f.
\end{aligned}
\end{equation}\\
where the stage and terminal costs can be defined as $\ell(x,u)=x^\top Qx+u^\top Ru,
V_f(x)=x^\top Px$, where $Q \succeq 0$, $R \succ 0$, and $P \succeq 0$.

\subsection{Probabilistic tube}

Like tube-MPC with maximal uncertainty error bound, GP-MPC exhibits a probabilistic prediction error that constitutes a tube around the nominal trajectory. The following lemma gives the GP covariance bound:

\begin{myLem}[GP-induced uncertainty tube]
Consider the nonlinear system \eqref{nonlinear_system}, and its GP-based prediction model
\begin{equation}
    \hat{x}_{k+1|k}
    =A\hat{x}_{k|k}+Bu_k+\mu_N(\hat{x}_{k|k},u_k),
\end{equation}
where $\hat{x}_{k|k}=x_k$. Suppose that, over the operating domain, the GP approximation
error and process disturbance satisfy
\begin{equation}
    \|g^*(x,u)-\mu_N(x,u)\|\leq\bar\epsilon_N,
    \qquad \|w_k\|\leq\bar w,
\end{equation}
and that $\mu_N(x,u)$ is Lipschitz continuous in $x$ with
constant $L_\mu$.

Define the prediction error $e_{k+i|k}=x_{k+i}-\hat{x}_{k+i|k}$, and it can be bounded by
\begin{equation}
    \|e_{k+i|k}\|\leq r_i,
\end{equation}
where $r_0=0, r_{i+1}=a r_i+\bar\epsilon_N+\bar w, a=\|A\|+L_\mu$.
Consequently, the actual state at $k+1$ belongs to the uncertainty tube
\begin{equation}
    x_{k+i}\in
    \hat{x}_{k+i|k}\oplus\mathbb B(r_i),
\end{equation}
where $\mathbb B(r_i)$ denotes a ball of radius $r_i$.
\end{myLem}

\begin{proof}
Subtracting the predicted dynamics from the actual system
dynamics and applying the triangle inequality gives
\begin{align}
    \|e_{k+i+1|k}\|
    \leq{}&(\|A\|+L_\mu)\|e_{k+i|k}\| \nonumber\\
    &+\bar\epsilon_N+\bar w.
\end{align}
Since $e_{k|k}=0$, the result follows recursively.
\end{proof}

\begin{myDef}[Probabilistic Tube]
Consider the uncertain nonlinear system $x_{k+1} = Ax_k+ Bu_{k}+ g(x,u)$, where $g^*(x_k,u_k)$ denotes the unknown dynamics and $w_k$ is a stochastic disturbance.
Given a GP posterior obtained from the dataset $\mathcal{D}_N$, let
$\bar{x}_{k+i|k}$ and $P_{k+i|k}$ denote the nominal predicted state and the covariance of the prediction error, respectively.
For a prescribed risk level $\delta_i\in(0,1)$, the probabilistic prediction tube at prediction step $i$ is defined as
\begin{equation}
    \mathcal{T}_{k+i|k}^{1-\delta_i}
    =
    \left\{
    x\in\mathbb{R}^n:
    \left(x-\bar{x}_{k+i|k}\right)^\top
    P_{k+i|k}^{-1}
    \left(x-\bar{x}_{k+i|k}\right)
    \leq
    \chi^2_{n,1-\delta_i}
    \right\},
\end{equation}
where $\chi^2_{n,1-\delta_i}$ denotes the $(1-\delta_i)$-quantile of the chi-square distribution with $n$ degrees of freedom. where $\bar{x}_{k+i|k}$ denotes the nominal predicted state and
$P_{k+i|k}\in\mathbb{R}^{n\times n}$ is the conditional covariance matrix of the prediction error
$e_{k+i|k}=x_{k+i|k}-\bar{x}_{k+i|k}$, defined as $P_{k+i|k}= \mathbb{E}\left[ e_{k+i|k}e_{k+i|k}^{\top}
        \mid \mathcal{D}_N\right]$. 

The tube is required to satisfy
\begin{equation}
    \Pr\left(
    x_{k+i|k}
    \in
    \mathcal{T}_{k+i|k}^{1-\delta_i}
    \,\middle|\,
    \mathcal{D}_N
    \right)
    \geq
    1-\delta_i.
\end{equation}
\end{myDef}

\begin{myLem}[\cite{Lederer2019NIPS}]
    Consider a GP with isotropic, decreasing covariance kernel $k(\cdot)$, an input training data set $\mathbb{D}_{N}^{x}=\{x^{i}\}_{i=1}^{N}$ and observation noise variance $\sigma^{2}$. Let $\mathbb{B}_{\rho}(x)=\{x^{\prime}\in\mathbb{D}_{N}^{x}:\Vert x^{\prime}-x\Vert\leq\rho\}$ denote the training data set restricted to a ball around $x$ with radius $\rho$. Then, for each $x\in\mathbb{X}$, the posterior variance is bounded by
    \begin{equation}
        \sigma^{2}_{N}(x)\leq k(0)-\frac{k^{2}(\rho)}{k(0)+\frac{\sigma^{2}_{n}}{\vert\mathbb{B}\_{\rho}(x)\vert}}
    \end{equation}
\end{myLem}

\section{Model prediction analysis}\label{MPC_forward_analysis}

\subsection{One-step prediction error}

Consider the nonlinear system described by a linear nominal model
and a GP residual:
\begin{equation}
    x_{k+1}
    = Ax_k+Bu_k+g^*(x_k,u_k)+w_k,
    \label{eq:true_system}
\end{equation}
where $g^*(x_k,u_k)$ denotes the unknown residual dynamics and
$w_k$ is a bounded disturbance satisfying
$\|w_k\|\leq \bar w$.

Define the one-step prediction error as
$e_{k+1|k}=x_{k+1}-\hat{x}_{k+1|k}$.
One has 
\begin{equation}
    e_{k+1|k}
    =g^*(x_k,u_k)-\mu_N(x_k,u_k)+w_k.
    \label{eq:one_step_error}
\end{equation}

Suppose that the GP approximation error is bounded over the
considered operating domain as
\begin{equation}
    \|g^*(x,u)-\mu_N(x,u)\|
    \leq \bar{\epsilon}_N.
    \label{eq:gp_error_bound}
\end{equation}
It follows that the one-step prediction error satisfies
\begin{equation}
    \|e_{k+1|k}\|
    \leq \bar{\epsilon}_N+\bar w.
    \label{eq:one_step_bound}
\end{equation}

\subsection{Multi-prediction error}

For multi-step predictions, consider the recursive prediction
model
\begin{equation}
    \hat{x}_{k+i+1|k}
    =A\hat{x}_{k+i|k}+Bu_{k+i}
    +\mu_N(\hat{x}_{k+i|k},u_{k+i}),
    \label{eq:multi_step_prediction}
\end{equation}
with $\hat{x}_{k|k}=x_k$. Define the $i$-step prediction error  $e_{k+i|k}=x_{k+i}-\hat{x}_{k+i|k}$. Subtracting \eqref{eq:multi_step_prediction} from the actual system dynamics gives
\begin{align}
    e_{k+i+1|k}
    ={}& Ae_{k+i|k}
    +g^*(x_{k+i},u_{k+i}) \nonumber\\
    &-\mu_N(\hat{x}_{k+i|k},u_{k+i})
    +w_{k+i}.
    \label{eq:multi_step_error}
\end{align}

Adding and subtracting $\mu_N(x_{k+i},u_{k+i})$ yields
\begin{align}
    e_{k+i+1|k}
    ={}& Ae_{k+i|k}
    +\tilde g_{k+i}
    +\Delta\mu_{k+i}
    +w_{k+i},
    \label{eq:error_decomposition}
\end{align}
where
\begin{align}
    \tilde g_{k+i}
    &=
    g^*(x_{k+i},u_{k+i})
    -\mu_N(x_{k+i},u_{k+i}),\\
    \Delta\mu_{k+i}
    &=
    \mu_N(x_{k+i},u_{k+i})
    -\mu_N(\hat{x}_{k+i|k},u_{k+i}).
\end{align}

Assume that the GP posterior mean is Lipschitz continuous
with respect to the state, i.e.,
\begin{equation}
    \|\mu_N(x,u)-\mu_N(\hat{x},u)\|
    \leq L_\mu\|x-\hat{x}\|.
    \label{eq:gp_lipschitz}
\end{equation}
Using \eqref{eq:gp_error_bound}, \eqref{eq:gp_lipschitz},
and the disturbance bound, one obtains
\begin{equation}
    \|e_{k+i+1|k}\|
    \leq
    a\|e_{k+i|k}\|+\bar{\epsilon}_N+\bar w,
    \label{eq:error_recursion_bound}
\end{equation}
where $a=\|A\|+L_\mu$.

Since $e_{k|k}=0$, recursively applying
\eqref{eq:error_recursion_bound} gives
\begin{equation}
    \|e_{k+i|k}\|
    \leq
    \sum_{j=0}^{i-1}a^j
    (\bar{\epsilon}_N+\bar w).
\end{equation}
Consequently, for $a\neq 1$,
\begin{equation}
    \|e_{k+i|k}\|
    \leq
    \frac{1-a^i}{1-a}
    (\bar{\epsilon}_N+\bar w).
    \label{eq:multi_step_error_bound}
\end{equation}

Consider the approximation error $g(z)-\hat{g}(z)\leq\beta\sigma$, and the true system \eqref{nonlinear_system}, one has the prediction error:

\begin{equation}
    \vert f - \hat{f}_{\mu}\vert \leq \beta \sigma(z) 
\end{equation}

\subsection{Constraint tightening}

Consider the state constraint set $
    \mathcal X=\{x\in\mathbb R^n:Hx\leq h\},
    \label{eq:state_constraint}$, where $H$ and $h$ define the admissible state region.

Let the GP-based nominal prediction be denoted by
$\hat{x}_{k+i|k}$, and define the prediction error as
$e_{k+i|k}=x_{k+i}-\hat{x}_{k+i|k}$.
According to the multi-step prediction error bound,
\begin{equation}
    \|e_{k+i|k}\|\leq r_i,
\end{equation}
where $r_i$ is recursively given by
\begin{equation}
    r_0=0,\qquad
    r_{i+1}=a r_i+\bar{\epsilon}_N+\bar w.
\end{equation}

The following result provides a sufficient condition for
robust satisfaction of the state constraints.

\begin{myLem}[Robust constraint tightening]
If the nominal predicted state satisfies
\begin{equation}
    H_j\hat{x}_{k+i|k}
    \leq h_j-\|H_j\|_*r_i,
    \label{eq:tightened_state_constraint}
\end{equation}
for all $j$ and $i=1,\ldots,N_p$, then the actual predicted
state satisfies $x_{k+i}\in\mathcal X$ over the prediction
horizon.
\end{myLem}

\begin{proof}
Since $x_{k+i|k}=\hat{x}_{k+i|k}+e_{k+i|k}$, it follows that
\begin{align}
    H_jx_{k+i|k}
    &\leq H_j\hat{x}_{k+i|k}
       +\|H_j\|_*\|e_{k+i|k}\| \nonumber\\
    &\leq H_j\hat{x}_{k+i|k}+\|H_j\|_*r_i\\
    &\leq h_j.
\end{align}
Therefore, $x_{k+i|k}\in\mathcal X$.
\end{proof}

Accordingly, the state constraints in the GP-MPC problem
can be replaced by the tightened constraints
\begin{equation}
    H\hat{x}_{k+i|k}\leq h-\mathbf r_i,
    \qquad i=1,\ldots,N_p,
    \label{eq:gp_mpc_constraint_tightening}
\end{equation}
where $
    \mathbf r_i= r_i
    \begin{bmatrix}
        \|H_1\|_* & \cdots & \|H_{n_c}\|_*
    \end{bmatrix}^{\mathsf T}$.

\subsection{Terminal set design}

Consider a terminal set defined as $\mathcal X_f=\{x\in\mathbb R^n:H_fx\leq h_f\}$. Since the actual terminal state differs from its GP-based prediction due to residual approximation errors, the terminal constraint is tightened according to the multi-step prediction error bound.

\begin{myLem}[Robust terminal constraint]
Suppose that the terminal prediction error satisfies
\begin{equation}
    \|e_{k+N_p|k}\|\leq r_{N_p}.
\end{equation}
Then, the actual terminal state satisfies
$x_{k+N_p}\in\mathcal X_f$ if the nominal predicted terminal
state satisfies
\begin{equation}
    \hat{x}_{k+N_p|k}\in
    \mathcal X_f\ominus\mathbb B(r_{N_p}).
    \label{eq:terminal_tightening}
\end{equation}
\end{myLem}

\begin{proof}
By the definition of the prediction error,
$x_{k+N_p}=\hat{x}_{k+N_p|k}+e_{k+N_p|k}$.
Thus, the tightened terminal constraint implies
\begin{align}
    H_fx_{k+N_p}
    &\leq H_f\hat{x}_{k+N_p|k}
    +\|H_f\|_*r_{N_p}\\
    &\leq h_f.
\end{align}
Hence, $x_{k+N_p}\in\mathcal X_f$.
\end{proof}

\section{Safe exploration}\label{safe_exploration}
\subsection{Safe exploration using GP-MPC}

This subsection designs uncertainty-aware safe exploration that makes use of the uncertainty information to design an exploration policy that enables collecting informative samples from the system. This is also known as active learning in MPC [Ref]. The purpose is to select actions that drive the states to less uncertain state regions and collect samples to get more informative samples to update the model. To measure the uncertainty reduction of each samples, we introduce the information gain defined as the mutual information between the unknown dynamics and a prospective observation:

\begin{myDef}[Information gain]
\label{def:epistemic_information_gain}
Consider a GP model with posterior distribution $g(z)\mid\mathcal D_N \sim \mathcal{N}(\mu_N(z),\Sigma_N(z))$.
Assuming noise-free observations, the epistemic information gain
obtained by acquiring a new sample at $z$ is defined as
\begin{equation}
\begin{aligned}
    \mathcal I_N(z)
    &:=    I\bigl(f(z);g\mid z,\mathcal D_N\bigr)\\
    &=
    H\bigl(g(z)\mid\mathcal D_N\bigr)\\
    &=
    \frac{1}{2}
    \log\det\bigl(2\pi e\,\Sigma_N(z)\bigr),
\end{aligned}
\label{eq:epistemic_information_gain}
\end{equation}
where $y=f(z)$ denotes the noise-free observation and
$H(\cdot)$ denotes differential entropy.
\end{myDef}

\begin{myRem}
    In the noise-free case, information gain is exactly the current epistemic uncertainty entropy at the queried point. If one only care about comparing different \(z\), the constant term can be omitted, giving the equivalent criterion $\mathcal{I}_{\mathcal{N}}(z)\infty \log \det \Sigma_{N}(z)$, For a scaler GP, $\mathcal{I}_{\mathcal{N}}(z)= \frac{1}{2}\log \det \sigma^{2}_{N}(z)$. so maximizing information gain is equivalent to maximizing the GP posterior variance:
$\arg\max_z\mathcal I_N(z)
=
\arg\max_z\sigma_N^2(z)$. One terminology point: if you use this definition in a paper, I would call it “epistemic information gain” or “information content of a noise-free observation”, because the usual mutual-information expression with \(R^{-1}\) is formulated for noisy observations.
\end{myRem}

\begin{equation}
\begin{aligned}
    \mathcal I_N(z)
    &=
    I\left(f;y\mid z,\mathcal D_N\right)\\
    &=
    \frac{1}{2}
    \log\det\left(
    I+R^{-1}\Sigma_N(z)
    \right),
\end{aligned}
\label{eq:single_step_information_gain}
\end{equation}
where $R$ denotes the covariance matrix of the observation
noise. Maximizing $\mathcal I_N(z)$ favors state--input
pairs at which the GP model exhibits high predictive
uncertainty relative to the observation noise. 

For receding-horizon control, let $H$ denote the prediction horizon and define the predicted state-input sequence as $ Z_{k:k+H-1} = \left\{z_{0|k},z_{1|k},\ldots,z_{H-1|k}\right\}$, where $z_{j|k}=(x_{j|k},u_{j|k})$.
    
The cumulative information gain over the prediction horizon is defined by
\begin{equation}
\begin{aligned}
    \mathcal I_{N,H}
    &=
    I\left(
    f;y_{k:k+H-1}
    \mid Z_{k:k+H-1},\mathcal D_N
    \right)\\
    &=
    \frac{1}{2}
    \log\det\left(
    I+R_H^{-1}K_N(Z_{k:k+H-1})
    \right),
\end{aligned}
\label{eq:horizon_information_gain}
\end{equation}
where $R_H$ is the joint observation-noise covariance
over the prediction horizon, and
$K_N(Z_{k:k+H-1})$ is the joint GP posterior covariance
matrix evaluated along the predicted state--input sequence.
This formulation accounts for the correlations between
prospective observations and therefore avoids treating
information acquired at different prediction steps as
independent.

The safe exploration policy is solved from the following information-gain-maximizing MPC:

\begin{equation}\label{GP_MPC_formulation}
\begin{aligned}
\min_{\textbf{x}^{n},\textbf{u}} \quad & \sum_{k=0}^{H-1}\left[ \underbrace{\ell(x^{n}_{i|k},u_{i|k})+V_{f}(x^{n}_{H|k})}_{\text{value function}}-\beta_k\mathcal I_{N,H}\right]\\
\text{s.t.}\quad & \forall i\in \mathbb{Z}^{+}_{[0,H-1]},\forall n\in\mathcal{N}_{k},\\
& x^{n}_{0|k} = x(k),\\
& x^{n}_{i+1|k}=f(x^{n}_{i|k})+B_{d}g^{n}(x^{n}_{i|k},u_{i|k})\\
&x^{n}_{i|k}\in\mathcal{X}\circleddash \mathcal{B}_{\xi},u_{i|k}\in\mathcal{U},\\
& x^{n}_{H|k}\in \mathcal{X}_{f}\circleddash\mathcal{B}_{c_{H-1}}
\end{aligned}
\end{equation}\\
where $\mathbf u$ denotes the sequence of optimization
variables, $\ell(\cdot,\cdot)$ is the nominal stage cost, $V_f(\cdot)$ is the terminal cost, and $\beta_k\geq0$
determines the trade-off between nominal control
performance and information-seeking exploration.
The negative information-gain term encourages the
controller to visit state--input regions where the GP
dynamics model has high epistemic uncertainty.

\textbf{Robustness under epistemic uncertainty}

Given the variance bound of GP prediction, we consider the robustness property of a controller, which is concerned in many control researches. Reference \cite{BerkenkampECC2015} develops a robust controller for a linearized system that stabilizes the nonlinear system under interval uncertainties. As epistemic uncertainty is also a source of uncertainty for a stochastic model for a deterministic dynamical system.

\begin{myLem}[\cite{Lederer2019NIPS}]
    Consider a sequence of points $\mathbb{D}_{\infty}^{x}=\{x^{(i)}\}_{i}^{\infty}$ which is generated by drawing from a probability distribution with density $p(\cdot)$. If there exists a non-increasing function $\rho:\mathbb{N}\rightarrow \mathbb{R}_{+}$ and constants $c,\epsilon\in\mathbb{R}_{+}$ such that $\lim_{N\rightarrow\infty}\rho(N)\rightarrow0$, $\int_{\left\{x^{\prime}\in\mathbb{X}:\,\|x-x^{\prime}\|\leq\rho(N)\right\}}p(x^{\prime})\,dx^{\prime}\geq cN^{-1+\epsilon}$. Then, the sequence $\vert \mathbb{B}_{\rho(N)}(x)\vert$ asymptotically behaves as $\mathcal{O}(N^{\epsilon})$ a.s.
\end{myLem}

\subsection{Bayesian Optimization}

In a standard GP regression model with a Gaussian kernel, each new training sample adds one row and one column to the kernel matrix. It does not mean adding another kernel function. Consider a dataset contains $N$ samples: $\mathcal{D}_{N}=\{(z_{i},y_{i})\}^{N}_{i=1}$, the kernel matrix is
\begin{equation}
    K_{N}=\begin{bmatrix}
        k(z_{1},z_{1}) &\cdots &k(z_{1},z_{1})\\
        \cdots &\cdots \cdots\\
        k(z_{N},z_{1})&\cdots&k(z_{N},z_{N})
    \end{bmatrix}\in\mathbb{R}^{N\times N}
\end{equation}

When a new sample $(z_{N+1},y_{N+1})$ arrives, the updated matrix becomes
\begin{equation}
    K_{N+1}=\begin{bmatrix}
        K_{N} & k_{N}(z_{N+1})\\
        k_{N}(z_{N+1})^{T}& k_{N}(z_{N+1})        
    \end{bmatrix}
\end{equation}\\
where $k_{N}(z_{N+1})$ contains the kernel evaluations between the new sample and all existing samples. So, the kernel function itself remains unchanged. Only the kernel matrix grows.

The computation complexity for store kernel matrix is $\mathcal{O}(N^{2})$, Compute matrix inverse / Cholesky factorization from scratch $\mathcal{O}(N^{3})$, predict at one new point $\mathcal{O}(N^{2})$. For online identification, this can become impractical when the number of samples grows continuously.

However, it is not necessary to recompute the entire matrix inverse. One can use rank-one Cholesky updates to incorporate new samples more efficiently. This reduces the cost of each update, although prediction and storage still grow with $N$.

The question is how to handle a large number of online samples? (1) The previous methods are sparse GP that retains a limited number of inducing points to reduces memory and computation. (2) Fixed-size dictionary. Keep only representative samples; (3) Sliding window. Retain only the most recent M samples (Adapts to changing dynamics); (4) Online sparse GP. Add informative samples and remove redundant ones (Balances accuracy and complexity)

\textbf{Fixed-size sparse GP.} For example, mainrain a dictionary $\mathcal{Z}_{N}=\{z_{1},\cdots,z_{M}\}$, and update the model using only these representative samples. A new sample is incorporated only if it provides sufficient new information, for example, if its predictive variance is sufficiently large. A simple selection condition is

\begin{equation}
    \sigma^{2}_{N}(z_{N+1})>\sigma^{2}_{th}
\end{equation}

This avoids adding highly redundant samples.

\textbf{Trade-off between constraint satisfaction and information gain maximization}

To improve model accuracy while maintaining constraint satisfaction, an information-seeking MPC is formulated using a scaled Gaussian process (GP) residual model. Consider the nonlinear system \eqref{nonlinear_system}. The residual is approximated by a GP with predictive mean $\mu_{\mathrm{GP}}(z)$ and standard deviation $\sigma_{\mathrm{GP}}(z)$. To constrain the variation of the learned residual model, the predictive mean is scaled as
\begin{equation}
\hat r(z)=c\mu_{\mathrm{GP}}(z),
\qquad
c=\min\left\{1,\frac{L_r}{L_{\mathrm{GP}}}\right\},
\end{equation}
where $L_r$ is a prescribed Lipschitz bound and $L_{\mathrm{GP}}$ is an upper bound on the gradient norm of the GP predictive mean over the operating domain. The resulting nominal prediction model is
\begin{equation}
\bar x_{k+1|t}
=A\bar x_{k|t}+Bu_{k|t}+b
+c\mu_{\mathrm{GP}}(z_{k|t}).
\end{equation}

Exploration is encouraged by incorporating a GP-based information-gain term into the finite-horizon MPC objective. Specifically, the control sequence is obtained by solving
\begin{equation}
\begin{aligned}
\min_{\mathbf u_t}\quad
&\sum_{k=0}^{N-1}
\ell(\bar x_{k|t},u_{k|t})
+V_f(\bar x_{N|t})-\lambda_{\mathrm{IG}}
\sum_{k=0}^{N-1}
\mathcal I(z_{k|t}),
\end{aligned}
\end{equation}
subject to the nominal prediction dynamics and the constraints specified below. Here, $\mathbf u_t=\{u_{k|t}\}_{k=0}^{N-1}$, $\lambda_{\mathrm{IG}}\geq0$ determines the exploration--performance trade-off, and
\begin{equation}
\mathcal I(z)=
\frac{1}{2}\log\left(
1+\frac{\sigma_{\mathrm{GP}}^2(z)}
{\sigma_{\mathrm{noise}}^2}
\right)
\end{equation}
serves as an approximate information-gain measure for a scalar GP observation with Gaussian noise variance $\sigma_{\mathrm{noise}}^2$.

Safety is enforced by accounting for the discrepancy between the true residual and its scaled GP approximation. Let
\begin{equation}
r(z)-c\mu_{\mathrm{GP}}(z)\in\mathcal W(z),
\end{equation}
where $\mathcal W(z)$ is a valid deterministic or probabilistic prediction-error set. The resulting state-prediction error is bounded by a set $\mathcal E_k$, propagated according to the adopted uncertainty model. Robust state constraints are then imposed through
\begin{equation}
\bar x_{k|t}\in\mathcal X\ominus\mathcal E_k,
\qquad
u_{k|t}\in\mathcal U,
\end{equation}
where $\ominus$ denotes the Pontryagin set difference. A suitable terminal constraint
\begin{equation}
\bar x_{N|t}\in\mathcal X_f
\end{equation}
is included to support recursive feasibility and closed-loop stability.

The proposed formulation balances nominal control performance and information acquisition while explicitly accounting for model uncertainty in the safety constraints. Formal safety and stability guarantees require valid prediction-error bounds, a consistent uncertainty-propagation scheme, and an appropriate terminal invariant set and terminal control law. In particular, scaling the GP predictive mean constrains its variation only when the gradient bound is valid; it does not, by itself, guarantee bounded prediction error or safe exploration.

\begin{figure}[htbp]
    \centering
    \includegraphics[width=0.7\linewidth]{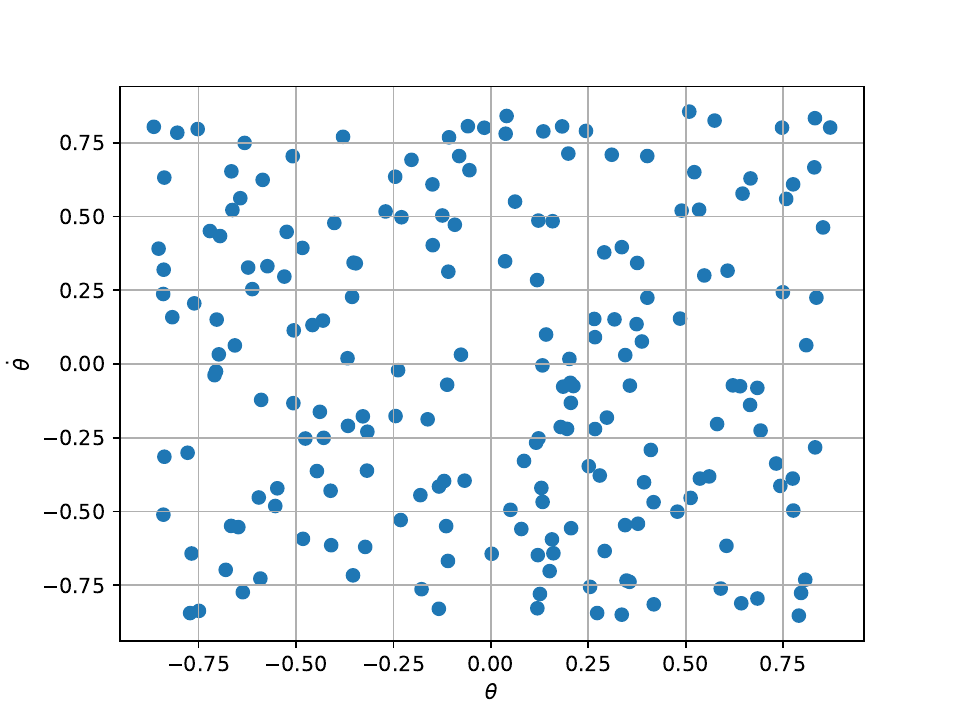}
    \caption{Training samples generated from $\theta\in[-50^{\circ},50^{\circ}]$,$\dot{\theta}\in[-50^{\circ}/s,50^{\circ}/s]$}
    \label{fig:training_samples}
\end{figure}

\begin{figure}
    \centering
   \includegraphics[width=1.0\linewidth]{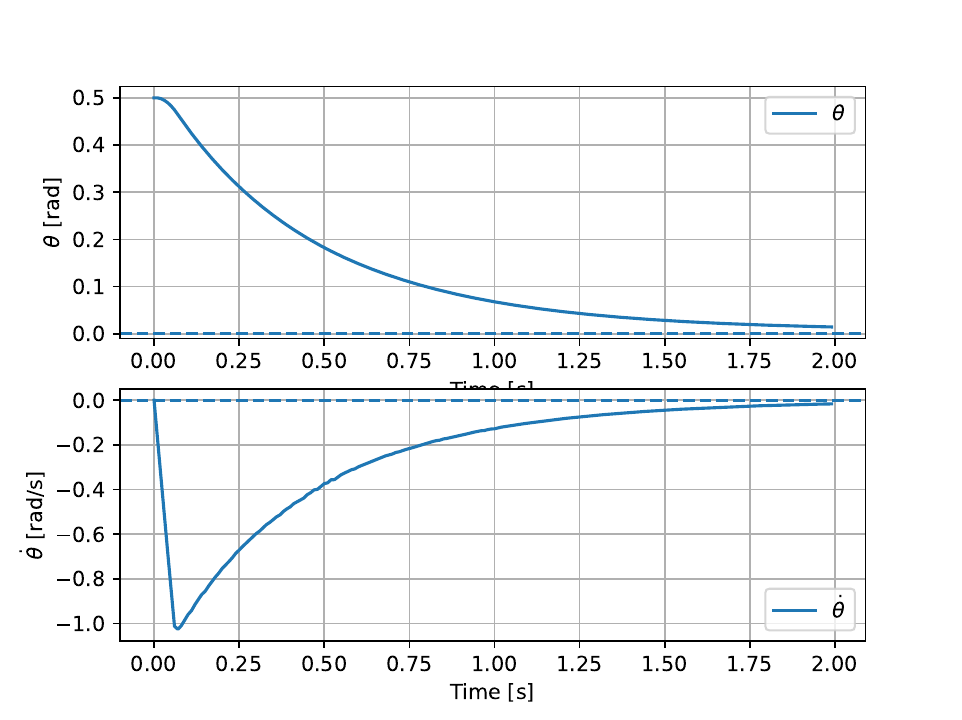}
    \caption{States and action.}\label{TS-IHDP_dirgram}
\end{figure}

\begin{figure}
    \centering
   \includegraphics[width=0.95\linewidth]{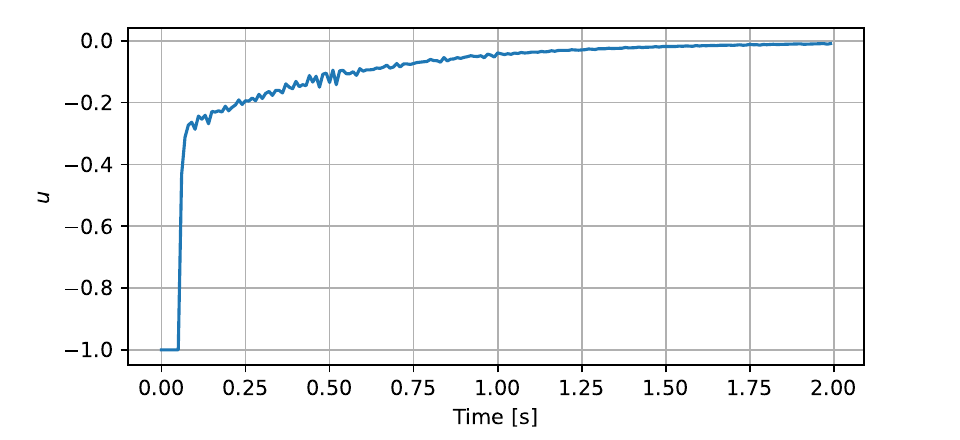}
    \caption{States and action.}\label{TS-IHDP_dirgram}
\end{figure}

\begin{figure}
    \centering
   \includegraphics[width=0.8\linewidth]{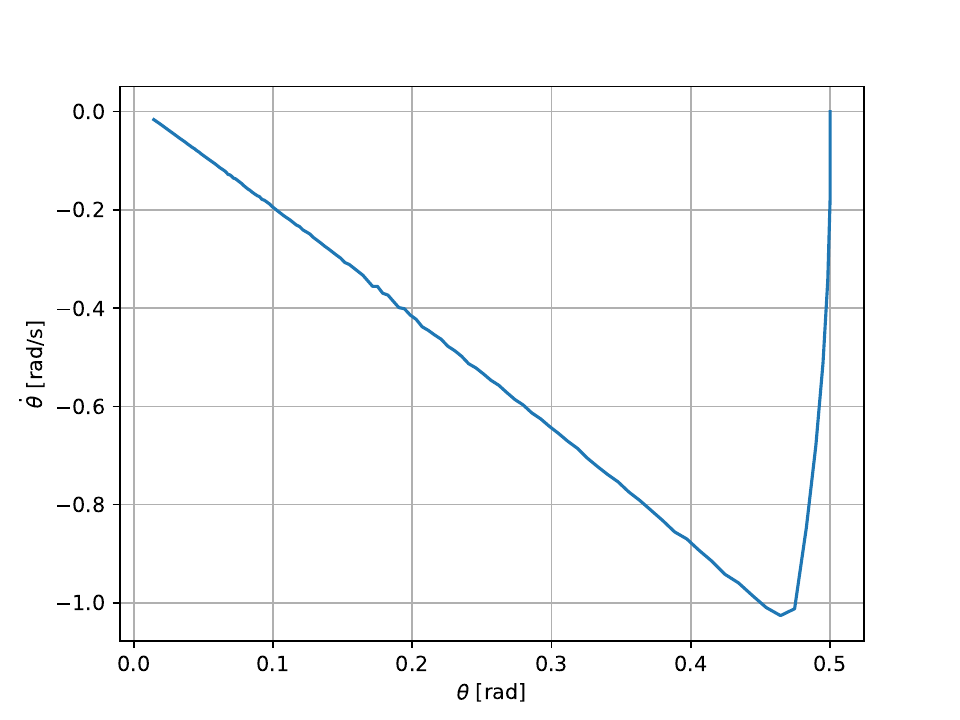}
    \caption{state trajectory.}\label{TS-IHDP_dirgram}
\end{figure}


Bayesian inference provides a principled framework for updating
prior knowledge about an unknown function using newly acquired
observations. Consider an unknown function
$f:\mathcal Z\rightarrow\mathbb R$, for which the prior
distribution is described by a Gaussian process:
\begin{equation}
    f(\cdot)\sim\mathcal{GP}
    \left(m_0(\cdot),k_0(\cdot,\cdot)\right),
    \label{eq:gp_prior}
\end{equation}
where $m_0(\cdot)$ and $k_0(\cdot,\cdot)$ denote the prior mean
and covariance functions, respectively.

Suppose that a new observation is obtained as
\begin{equation}
    y_{N+1}=f(z_{N+1})+\epsilon_{N+1},
    \label{eq:gp_observation}
\end{equation}
where $\epsilon_{N+1}\sim\mathcal N(0,\sigma_\epsilon^2)$
represents Gaussian observation noise. Given the existing
dataset
\begin{equation}
    \mathcal D_N=
    \{(z_i,y_i)\}_{i=1}^{N},
\end{equation}
Bayes' rule yields the updated posterior distribution:
\begin{equation}
    p(f\mid\mathcal D_{N+1})
    =
    \frac{
    p(y_{N+1}\mid f,\mathcal D_N)
    p(f\mid\mathcal D_N)}
    {p(y_{N+1}\mid\mathcal D_N)}.
    \label{eq:bayesian_update}
\end{equation}

Since the prior and observation likelihood are Gaussian,
the posterior remains a Gaussian process:
\begin{equation}
    f(\cdot)\mid\mathcal D_{N+1}
    \sim
    \mathcal{GP}
    \left(m_{N+1}(\cdot),k_{N+1}(\cdot,\cdot)\right).
    \label{eq:gp_posterior}
\end{equation}

Specifically, the posterior mean is updated according to
\begin{equation}
\begin{aligned}
    m_{N+1}(z)
    ={}&m_N(z)
    +\frac{k_N(z,z_{N+1})}
    {k_N(z_{N+1},z_{N+1})+\sigma_\epsilon^2}\\
    &\quad\cdot
    \left[y_{N+1}-m_N(z_{N+1})\right],
\end{aligned}
\label{eq:gp_online_mean}
\end{equation}
and the posterior covariance is given by
\begin{equation}
\begin{aligned}
    k_{N+1}(z,z')
    ={}&k_N(z,z')\\
    &-\frac{
    k_N(z,z_{N+1})k_N(z_{N+1},z')}
    {k_N(z_{N+1},z_{N+1})+\sigma_\epsilon^2}.
\end{aligned}
\label{eq:gp_online_covariance}
\end{equation}

Here, $m_N(\cdot)$ and $k_N(\cdot,\cdot)$ denote the posterior
mean and covariance functions conditioned on the first $N$
observations. The term
$y_{N+1}-m_N(z_{N+1})$ represents the prediction residual,
whereas the covariance-dependent coefficient determines
the influence of the new observation on the posterior mean.

The corresponding posterior variance is
\begin{equation}
    \sigma_{N+1}^2(z)=k_{N+1}(z,z).
    \label{eq:gp_online_variance}
\end{equation}
Thus, each new observation updates both the estimated function
and its associated predictive uncertainty.

\noindent\textit{Notation:}
Here, $\mathcal Z$ denotes the input space, and
$f:\mathcal Z\rightarrow\mathbb R$ is the unknown function to
be estimated. The set
$\mathcal D_N=\{(z_i,y_i)\}_{i=1}^{N}$ denotes the training
dataset containing $N$ input--output observations, where
$z_i\in\mathcal Z$ and $y_i\in\mathbb R$.
The functions $m_N(\cdot)$ and $k_N(\cdot,\cdot)$ represent
the posterior mean and covariance functions conditioned on
$\mathcal D_N$, respectively. In particular,
$\sigma_N^2(z)=k_N(z,z)$ denotes the posterior variance at
the query point $z$. The quantity
$\sigma_\epsilon^2$ denotes the variance of the Gaussian
observation noise, and $z_{N+1}$ and $y_{N+1}$ denote the
input and corresponding output of the newly acquired sample.
The notation $\mathcal{GP}(m_N,k_N)$ represents a Gaussian
process with mean function $m_N$ and covariance function $k_N$.

\section{Case study}\label{section_simulation}

The discrete-time nonlinear pendulum dynamics are $\theta(k+1) =\theta(k)+\Delta t \dot{\theta}(k)$, $\dot{\theta}(k+1)=\dot{\theta}(k)+\Delta t (mgl\sin(\theta(k))-\lambda\dot{\theta}(k)+u(k))/ml^{2}$, where $m$ is mass, $g$ is gravity, $\theta$ is angle, and $\lambda>0$ is the fraction factor.  The state constraints are $\vert \dot{\theta}(k)\vert \leq 0.2 \ \text{rad/s}$, which leads to a barrier function $h(x)=\dot{\theta}^{2}_{\text{max}}-\dot{\theta}^{2}(k)$. $\dot{\theta}_{\text{max}}$ is the maximal angular rate. The initial stabilizing policy is designed based on the full knowledge of the dynamics as $\pi_{0}(k)=-mgl\sin(\theta)+\lambda \dot{\theta}-k_{1}\theta-k_{2}\dot{\theta}$. 


The constant weight $\lambda$ enforces a soft penalty that improves constraint satisfaction, but does not guarantee no violations of constraints. 

\textit{Training.} We select training samples $\mathcal{D}=\{(\theta^{i},\dot{\theta}^{i})\}^{N}_{i=1}\subset \mathcal{X}$, where $N$ is the number of sampled state points, $\mathcal{X}$ denotes the state space. It is intuitive that some samples are more likely to violate the constraints, and others near (0,0) may not violate the constraints, making $\lambda=0$.

\section{Conclusion}\label{section_conclusion}

\bibliographystyle{elsarticle-num}
\bibliography{cas-refs}

\end{document}